\documentclass[twocolumn,superscriptaddress,prl,aps]{revtex4-2}

\usepackage{amsfonts}
\usepackage{amssymb}
\usepackage{amsmath}
\usepackage{graphicx}
\usepackage{epsfig}
\usepackage{xcolor}
\usepackage{hyperref}
\usepackage{orcidlink}	

\hypersetup{colorlinks=true,linkcolor=blue,citecolor=blue,urlcolor=blue}

\begin{document}
		
\title{Half-integer non-Abelian topological insulators}
\author{Hanchao Wu\,\orcidlink{0000-0001-6687-5270}}
\affiliation{School of Physics, Zhengzhou University, Zhengzhou 450001, China}
\author{Huisheng Xu\,\orcidlink{0000-0001-9086-8097}}
\affiliation{School of Physics, Nankai University, Tianjin 300071, China}
\author{Luqi Yuan\,\orcidlink{0000-0001-9481-0247}}
\email{yuanluqi@sjtu.edu.cn}
\affiliation{State Key Laboratory of Photonics and Communications, School of Physics and Astronomy, Shanghai Jiao Tong University, Shanghai 200240, China}
\author{Liang Jin\,\orcidlink{0000-0003-1898-6317}}
\email{jinliang@nankai.edu.cn}
\affiliation{School of Physics, Nankai University, Tianjin 300071, China}

\begin{abstract}
Integer non-Abelian topological phases with inversion symmetry or related combined symmetries have expanded the scope of topological band theory; however, further exploration of non-Abelian topology without these symmetries has been hindered by non-quantized geometric phases arising from tangled Bloch bands. Here, we discover half-integer non-Abelian topological phases and develop a unified framework by treating a Hamiltonian and its inversion counterpart on equal footing. We demonstrate that the geometric phases of corresponding bands obey a quantized sum rule; the combined description admits an integer-valued topological characterization, whereas either Hamiltonian alone can exhibit half-integer topology associated with unpaired edge states. Through non-Hermitian analytic continuation, we reveal the geometric origin of half-integer topology and establish a gap-resolved bulk-boundary correspondence predicting the number of edge states in each band gap. Applying this framework to a tunable multiband lattice model, we demonstrate unique half-integer topological phenomena, including topological-phase-transition-induced switching of edge state localization and arrangement-dependent interface phenomena. Temporal-interface scattering provides signatures of these transitions. Our findings pave the way for the characterization and manipulation of half-integer non-Abelian topology, opening new opportunities for engineering topological matter.
\end{abstract}

\maketitle

\textit{Introduction}---Engineered lattice systems offer superior controllability and flexibility, providing versatile platforms for exploring topological phenomena and robust transport~\cite{MelloniNature20,JWangNRP26}. In Abelian topological phases, including quantum Hall, quantum spin-Hall, and quantum valley-Hall phases, the Chern, spin-Chern, and valley-Chern numbers characterize the corresponding bulk topologies and are associated with chiral, helical, and valley kink states, respectively~\cite{KhanikaevNP17,TORMP19}. In contrast, non-Abelian topological systems feature noncommutative holonomies and tangled Bloch bands, posing challenges to conventional topological characterization~\cite{BzdusekScience19,CTChanScience24}. Therefore, unraveling the intrinsic connection between non-Abelian bulk band topology and robust boundary effects remains a fundamental challenge~\cite{ZCheneLight21,HafeziPRA23,LeykamNRP26}.

To uncover band topology beyond Abelian classification, non-Abelian topology has been extensively explored in systems with inversion symmetry $\mathcal{P}$ or combined $\mathcal{PT}$ symmetry~\cite{BzdusekNP20,CTChanPRL22,YYangNC24,YFChenPRL24,XLZhangNC26}, where $\mathcal{T}$ denotes time reversal. In $\mathcal{PT}$-symmetric multiband systems, quaternion charges characterize the topology of band degeneracies, while topological edge states can form inversion-related pairs at opposite boundaries, as experimentally demonstrated in photonic and acoustic topological metamaterials~\cite{SZhangPRL20,CTChanNature21,JHJiangNP21,CTChanNC21}. However, non-Abelian topology in systems lacking both inversion symmetry and $\mathcal{PT}$ symmetry remains less understood, as the conventional quaternion-charge characterization based on these symmetries is no longer applicable. In such systems, the geometric phases of individual bands need \textit{not} be quantized to integer multiples of $\pi$~\cite{ZakPRL89,XMJinPRL21}, while unpaired edge states may emerge at a single boundary. This raises a fundamental question: Can such systems support distinct non-Abelian topological phases, and how can their bulk topology be related to unconventional boundary phenomena?

In this work, we develop a unified framework for half-integer non-Abelian topology by treating a Hamiltonian and its inversion counterpart on equal footing. We demonstrate that the geometric phases of corresponding bands obey a quantized sum rule even when the individual band phases are \textit{not} quantized, while the topological edge states of the two Hamiltonians form inversion-related pairs. Within this framework, the combined description admits an integer-valued topological characterization, whereas either Hamiltonian alone can exhibit half-integer topology associated with unpaired edge states. Through non-Hermitian analytic continuation, we reveal the geometric connection between half-integer topology and the half-integer topological charges of exceptional points (EPs), thereby establishing a gap-resolved bulk-boundary correspondence that predicts the number of edge states in each band gap. Furthermore, we demonstrate unique phenomena associated with these half-integer topological phases, including topological-phase-transition-induced switching of edge state localization and arrangement-dependent interface phenomena. Our findings provide fundamental insights into half-integer non-Abelian topology and offer new opportunities for engineering topological matter~\cite{McMahonNP23,NeshevNP26,SYuPRL26}.

\begin{figure}[tb]
\includegraphics[bb=0 0 535 195, width=8.7 cm, clip]{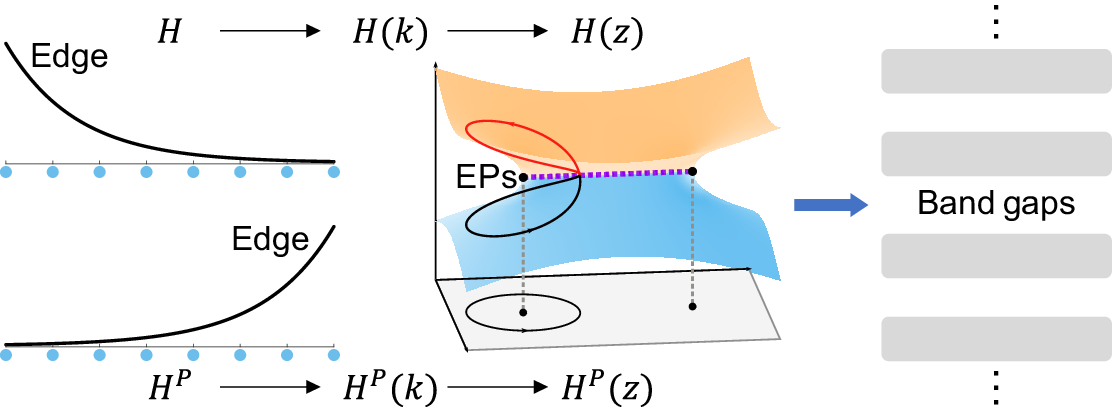}
\centering
\caption{Schematic illustration of the unified framework for half-integer non-Abelian topology. (Left) Topological edge states of $H$ and its inversion counterpart $H^{P}$ are localized at opposite boundaries, forming inversion-related pairs. (Center) The Bloch Hamiltonians $H(k)$ and $H^{P}(k)$ are extended into the complex $z$ plane through non-Hermitian analytic continuation, yielding the generally non-Hermitian Hamiltonians $H(z)$ and $H^{P}(z)$. (Right) The topological charges of EPs associated with individual band gaps provide a geometric basis for gap-resolved topological characterization.}
\label{fig1}
\end{figure}

\textit{General framework}---The unified framework for half-integer non-Abelian topology is schematically illustrated in Fig.~\ref{fig1}. We consider a Hamiltonian $H$ and its inversion counterpart $H^{P}=\mathcal{P}H\mathcal{P}^{-1}$, which are isospectral. Spatial inversion maps each eigenstate of $H$ onto a corresponding eigenstate of $H^{P}$ with the same eigenvalue. In particular, under open boundary conditions (OBCs), a topological edge state localized at one boundary of $H$ is mapped onto its counterpart at the opposite boundary of $H^{P}$, forming an inversion-related pair. At the level of band geometry, the geometric phases of corresponding bands satisfy the general relation $\Theta_{n}+\Theta_{n}^{P}=2m\pi$, where $m\in\mathbb{Z}$ and $n$ denotes the band index (see Supplemental Material A~\cite{SI} for a rigorous proof). In the inversion-symmetric limit $H=H^{P}$, this relation reduces to $\Theta_{n}=\Theta_{n}^{P}=m\pi$, recovering the well-known quantization of the geometric phases of individual bands~\cite{ZakPRL89}.

Consequently, in the absence of inversion symmetry ($H\neq H^{P}$), the geometric phases of individual bands need \textit{not} be quantized in integer multiples of $\pi$, and unpaired topological edge states may emerge at a single boundary under OBCs. In contrast, inversion-symmetric topological systems ($H=H^{P}$) support inversion-related pairs of edge states localized at opposite boundaries. This distinction motivates treating $H$ and $H^{P}$ on equal footing: their combined description admits an integer-valued ($\mathbb{Z}$) topological characterization, whereas either Hamiltonian alone can exhibit half-integer topology associated with unpaired edge states.

To characterize half-integer topology, we extend the Bloch Hamiltonians $H(k)$ and $H^{P}(k)$ into the complex $z$ plane through two distinct approaches. The Hermitian analytic continuation, defined by $e^{ik}\rightarrow z$ and $e^{-ik}\rightarrow z^{*}$~\cite{CTChanNature21,CTChanNC21}, preserves Hermiticity and allows only conventional diabolic degeneracies (DPs), which can carry integer topological charges~\cite{LJinPRL24,LJin25PRL,WHCPRB21}. However, this approach cannot reveal the half-integer topological charges of EPs underlying the topology considered here. In contrast, the non-Hermitian analytic continuation, defined by $e^{\pm ik}\rightarrow z^{\pm1}$~\cite{PollmannPRL18,ZWangPRL18}, yields $H(z)$ and $H^{P}(z)$, which are generally non-Hermitian and can host EPs carrying half-integer topological charges~\cite{SRotterNature16,BZhenScience18,GMaNRP22}. Both extensions recover the original Bloch Hamiltonians along the unit circle trajectory $z=e^{ik}$ ($|z|=1$). These EP charges provide a geometric basis for the half-integer topological characterization of individual band gaps.

\begin{figure}[tb]
\includegraphics[bb=0 0 416 389, width=8.7 cm, clip]{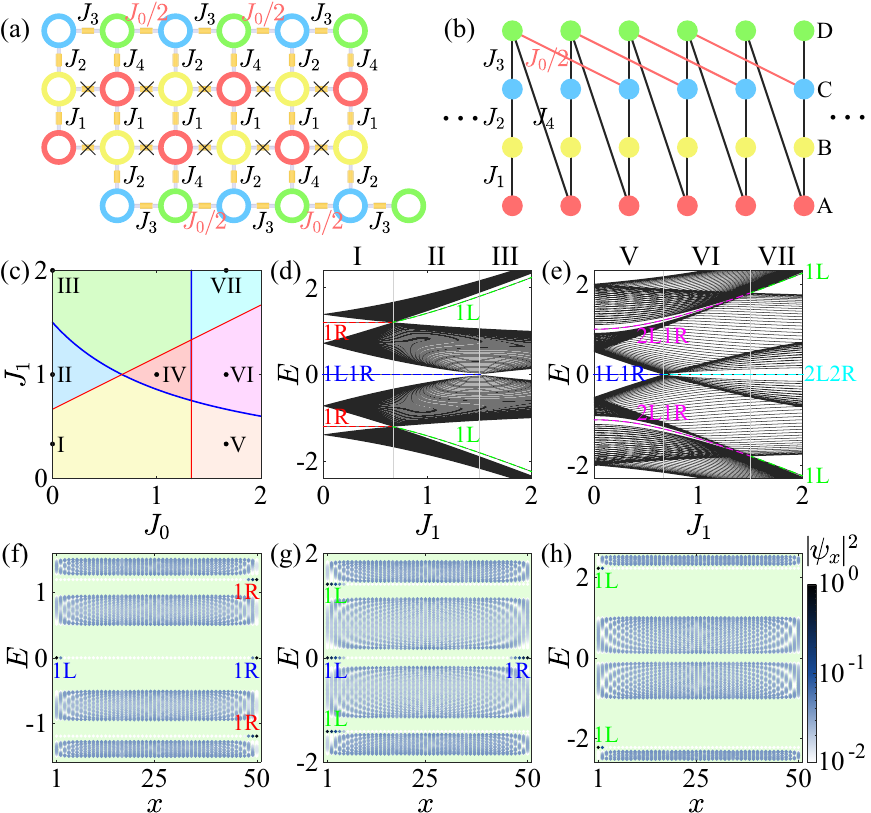}
\centering
\caption{(a) Schematic of a programmable lattice. (b) Topological lattice
implemented in the square ribbon in (a). (c) Phase diagram in the parameter
plane $J_{0}$-$J_{1}$ for $J_{2}=J_{4}=1$ and $J_{3}=2/3$. The blue solid
lines denote the central band gap closing, whereas the red solid lines
denote the top and bottom band gap closings. Energy spectra of $H_{\mathrm{OBC}}$ for (d) $J_{0}=0$ and (e) $J_0=5/3$. Energy spectra and eigenstates of $H_{\mathrm{OBC}}$ in (f) phase I, (g) phase II, and (h) phase III for $J_{1}=1/3$, $1$, and $2$, respectively, as marked in (c). The labels `1L', `1R', `2L', and `2R' denote the number of edge states localized at the left (L) and right (R) boundaries.}
\label{fig2}
\end{figure}

\begin{figure*}[tb]
\includegraphics[bb=0 0 613 282, width=17.8 cm, clip]{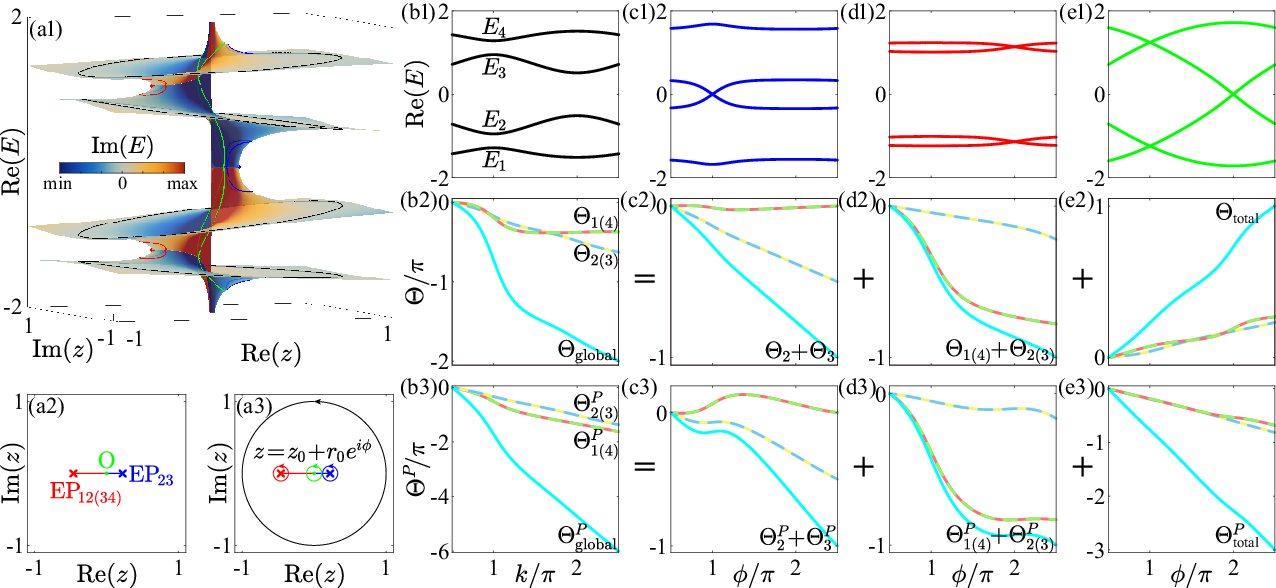}
\centering
\caption{(a) Complex energy bands of $H(z)$ and $H^P(z)$ in the complex $z$
plane, where the locations of the EPs and the origin are indicated. (b)--(e)
Spectra and accumulated geometric phases along different trajectories. (b)
The trajectory is the unit circle, which encloses the EPs and the origin.
(c) The trajectory encloses only $\mathrm{EP}_{23}$. (d) The trajectory
encloses $\mathrm{EP}_{12(34)}$. (e) The trajectory encloses only the
origin. Arrows indicate the encircling directions. $z_0$ is the coordinate
of the EP, and $r_0$ is set to $0.1$ in (c)--(e). The parameters are $J_{0}=0$, $J_{1}=1/3$, $J_{2}=J_{4}=1$, and $J_{3}=2/3$.}
\label{fig3}
\end{figure*}

\textit{Unpaired edge states}---To illustrate the framework and demonstrate half-integer topology, we consider a multiband model supporting unpaired edge states. Figure~\ref{fig2}(a) illustrates a programmable photonic lattice composed of microring resonators with individually tunable on-site potentials and inter-site couplings. Each square plaquette contains four site resonators colored red, yellow, blue, and green with an identical resonant frequency $\omega_{c}$. The individual lattice sites are controlled via thermo-optic or electro-optic phase shifters, while the coupling strengths are programmed using Mach-Zehnder interferometer-based tunable couplers~\cite{JWangNM24,RedondoNC24}. The mediated couplings between nearest-neighbor site resonators are denoted by five couplings $J_{1}$, $J_{2}$, $J_{3}$, $J_{4}$, and $J_{0}/2$. We highlight that rearranging the individual couplings reshapes the geometrical configuration, for example, $J_{0}$ plays the role of long-range coupling and generates large nontrivial topology. Relieved of the restrictions imposed by $\mathcal{P}$ and $\mathcal{PT}$ symmetries, the reconfigurability and flexibility of this programmable platform enable the realization of substantial topological lattices that support numerous Abelian and non-Abelian topological phases.

We implement OBCs by decoupling one resonator at the left end and three
resonators at the right end of the photonic lattice, which equivalently
creates a multi-band lattice $H$ as schematically illustrated in Fig.~\ref%
{fig2}(b), and its Bloch Hamiltonian reads 
\begin{equation}
H(k)=\left( 
\begin{array}{cccc}
0 & J_{1} & 0 & J_{4}e^{-ik} \\ 
J_{1} & 0 & J_{2} & 0 \\ 
0 & J_{2} & 0 & J_{3}+\frac{J_{0}}{2}e^{-2ik} \\ 
J_{4}e^{ik} & 0 & J_{3}+\frac{J_{0}}{2}e^{2ik} & 0%
\end{array}%
\right).  \label{Hk}
\end{equation}%
Figure~\ref{fig2}(c) displays the $J_{0}$-$J_{1}$ phase diagram, which
includes topological phases I to VII. Each band gap closing signifies a
topological phase transition and concurrently alters the edge states of $H$
under OBC, that is, $H_{\mathrm{OBC}}$.

The inversion symmetry is absent when either $J_{1}\neq J_{3}$ or $J_{0}\neq0$; then, the $\mathcal{PT}$ symmetry is also broken. Consequently, $H_{\mathrm{OBC}}$ may support unpaired edge states exclusively localized at a
single boundary. The energy spectra of $H_{\mathrm{OBC}}$ for $J_{0}=0$ and $%
J_{0}\neq0$ are shown in Figs.~\ref{fig2}(d) and~\ref{fig2}(e), respectively. Notably, the long-range coupling $J_{0}$ considerably enriches the band topology, giving rise to more intricate distributions of edge states.

The system has time-reversal symmetry $\mathcal{T}H(k)\mathcal{T}^{-1}=H(-k)$
with $\mathcal{T}=\mathcal{K}$, particle-hole symmetry $\mathcal{C}H(k)%
\mathcal{C}^{-1}=-H(-k)$ with $\mathcal{C}=U_{c}\mathcal{K}$, $U_{c}=\sigma
_{0}\otimes \sigma _{z}$, and chiral symmetry $\mathcal{S}H(k)\mathcal{S}%
^{-1}=-H(k)$ with $\mathcal{S}=U_{c}$, where $\mathcal{K}$ denotes the
complex conjugation operator. These symmetries place the system in the BDI
symmetry class. Nevertheless, the non-Abelian topological properties
considered here go beyond the conventional tenfold-way classification~\cite%
{RyuRMP16}. The energy bands $E_{n}(k)$ and eigenstates $\left\vert \psi
_{n}(k)\right\rangle $ are obtained from $H(k)\left\vert \psi
_{n}(k)\right\rangle =E_{n}(k)\left\vert\psi_{n}(k)\right\rangle$, where $n\in \left\{1,2,3,4\right\}$ denotes the band index. The multiband Berry
connection $\mathcal{A}_{mn}(k)=-i\left\langle \psi _{m}(k)\right\vert
\partial _{k}\left\vert \psi _{n}(k)\right\rangle $ exhibits a
noncommutative structure $[\mathcal{A}(k),\mathcal{A}(k^{\prime })]\neq 0$~%
\cite{CTChanScience24,ZeePRL84}, indicating that the topology cannot be fully characterized within the conventional Abelian framework. The non-quantized Berry phases of individual bands (Fig.~\ref{fig3}) are not suitable as topological characterization~\cite{HafeziNP13,LeykamPRL18,JeanPRL24}. Moreover, the absence of both $\mathcal{P}$ and $\mathcal{PT}$ symmetries precludes the quaternion-charge characterization of non-Abelian topology.

\begin{figure*}[tb]
\includegraphics[bb=0 0 492 92, width=17.8 cm, clip]{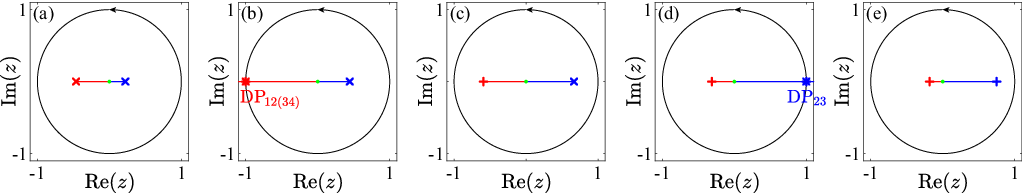}
\centering
\caption{Evolution and distribution of the EPs in the complex $z$
plane as $J_{1}$ varies. The symbols $+$ ($\times$) denote EPs with
topological charges $+1/2$ ($-1/2$), while red and blue indicate EPs
associated with the top/bottom and central band gaps, respectively. EPs
inside and outside the unit circle coalesce into a DP on the unit circle, closing the corresponding band gap and signaling a topological phase transition. The parameters are $J_{0}=0$, $J_{2}=J_{4}=1$, and $J_{3}=2/3$, with $J_{1}=1/3$, $2/3$, $1$, $3/2$, and $2$ for (a)--(e), respectively.}
\label{fig4}
\end{figure*}

\textit{Half-integer topological phases}---To address these limitations, we treat the Hamiltonian $H$ and its inversion counterpart $H^{P}$ on equal footing. Although the edge states of $H$ and $H^{P}$ form inversion-related pairs, either Hamiltonian can individually support unpaired edge states. Accordingly, we introduce a gap-resolved topological characterization $\mathcal{W}$, whose components can take half-integer values and are defined as 
\begin{equation}
\mathcal{W}\equiv(\mathcal{W}_{12},\mathcal{W}_{23},\mathcal{W}_{34})=\frac{1%
}{2\pi}(\bar{\Theta}_{12},\bar{\Theta}_{23},\bar{\Theta}_{34}),  \label{W}
\end{equation}
where $\bar{\Theta}_{ij}=(\Theta_{\mathrm{EP}_{ij}}+\Theta_{\mathrm{O}_{ij}}+\Theta_{\mathrm{EP}_{ij}}^{P}+\Theta_{\mathrm{O}_{ij}}^{P})/2$ denotes the averaged geometric phase associated with band gap $ij$, obtained by combining the contributions from $H(z)$ and $H^{P}(z)$. Here, $\Theta_{\mathrm{EP}_{ij}}$ and $\Theta_{\mathrm{O}_{ij}}$ denote the geometric-phase contributions arising from encircling the EPs associated with band gap $ij$ and the pole at the origin $\mathrm{O}$ ($z=0$), respectively, while the superscript $P$ labels the corresponding contributions from $H^{P}(z)$.

Using the non-Hermitian analytic continuation introduced above, we establish
a gap-resolved bulk-boundary correspondence for half-integer non-Abelian
topological phases: $2|\mathcal{W}_{ij}|$ predicts the number of topological
edge states within band gap $ij$ under OBCs. Remarkably, half-integer values
of $\mathcal{W}_{ij}$ allows odd number of edge states, including unpaired
states localized exclusively at a single boundary, in contrast to the paired
edge states localized at opposite boundaries in the Abelian and integer
non-Abelian topological phases.

The averaged geometric phases encode the underlying non-Abelian topology and
associated spectral braiding. We illustrate the procedure for phase I, and
the other phases can be analyzed similarly. Figure~\ref{fig3}(a1) shows the
identical complex energy spectra of $H(z)$ and $H^{P}(z)$, where the blue
dots denote $\mathrm{EP}_{23}$ and the red dots denote $\mathrm{EP}_{12}$
and $\mathrm{EP}_{34}$. Figure~\ref{fig3}(a2) shows the projections of these
EPs onto the complex $z$ plane, where Fermi arcs connect them to the origin~%
\cite{BZhenScience18}. Thus, the origin, as a singularity, acts as a
composite EP that encodes the overall spectral braiding. Figure~\ref{fig3}%
(a3) shows four closed trajectories encircling the EPs and the origin.
Figures~\ref{fig3}(b1)--\ref{fig3}(e1), \ref{fig3}(b2)--\ref{fig3}(e2), and %
\ref{fig3}(b3)--\ref{fig3}(e3) display the spectral evolution of $H(z)$ and $%
H^{P}(z)$, the accumulated geometric phases of $H(z)$, and those of $H^{P}(z)
$ along these trajectories, respectively.

Figure~\ref{fig3}(b) corresponds to the unit circle trajectory, along which $%
H(z)$ and $H^{P}(z)$ recover their respective Bloch Hamiltonians. Although
the geometric phases of individual bands are not quantized in integer
multiples of $\pi$, their sums over all four bands yield quantized global
geometric phases of $-2\pi$ for $H(z)$ [Fig.~\ref{fig3}(b2)] and $-6\pi$ for 
$H^{P}(z)$ [Fig.~\ref{fig3}(b3)]. Figure~\ref{fig3}(c) shows a trajectory
enclosing only $\mathrm{EP}_{23}$, yielding $\Theta_{2}+\Theta_{3}=%
\Theta_{2}^{P}+\Theta_{3}^{P}=-\pi$ [Figs.~\ref{fig2}(c2) and~\ref{fig2}%
(c3)]. Figure~\ref{fig3}(d) shows a trajectory enclosing both $\mathrm{EP}%
_{12}$ and $\mathrm{EP}_{34}$, yielding $\Theta_{1}+\Theta_{2}=-\pi$ and $%
\Theta_{3}+\Theta_{4}=-\pi$, with identical results for $H^{P}(z)$ [Figs.~%
\ref{fig3}(d2) and~\ref{fig3}(d3)]. Consequently, the gap-resolved
geometric-phase contributions from the EPs enclosed by the unit circle are
identical for $H(z)$ and $H^{P}(z)$, yielding 
\begin{equation}
\Theta_{\mathrm{EP}}\equiv(\Theta_{\mathrm{EP}_{12}},\Theta_{\mathrm{EP}%
_{23}},\Theta_{\mathrm{EP}_{34}})=(-\pi,-\pi,-\pi)_{\mathrm{EP}}.
\end{equation}

Figure~\ref{fig3}(e) shows a trajectory enclosing only the origin, yielding
total accumulated geometric phase of $\pi$ for $H(z)$ [Fig.~\ref{fig3}(e2)]
and $-3\pi$ for $H^{P}(z)$ [Fig.~\ref{fig3}(e3)]. The origin encodes the
combined braiding effects of $\mathrm{EP}_{12}$, $\mathrm{EP}_{23}$, and $%
\mathrm{EP}_{34}$, allowing its geometric-phase contribution to be
decomposed into gap-resolved components as 
\begin{equation}
\Theta_{\mathrm{O}}\equiv(\Theta_{\mathrm{O}_{12}},\Theta_{\mathrm{O}%
_{23}},\Theta_{\mathrm{O}_{34}}).
\end{equation}
Since $\mathrm{EP}_{12}$ and $\mathrm{EP}_{34}$ carry identical topological
charges, their corresponding geometric-phase contributions are equal.
Moreover, each second-order EP contributes a geometric phase of $\pm\pi$~%
\cite{SRotterNature16,BZhenScience18,GMaNRP22}. Accordingly, we obtain $\Theta_{\mathrm{O}}=(\pi,-\pi,\pi)$ and $\Theta_{\mathrm{O}}^{P}=(-\pi,-\pi,-\pi)$.

In summary, the global geometric phase of $-2\pi$ for $H(z)$ and $-6\pi$ for 
$H^{P}(z)$ admit gap-resolved decompositions into EP and origin
contributions, given by $(-\pi,-\pi,-\pi)_{\mathrm{EP}}+(\pi,-\pi,\pi)_{%
\mathrm{O}}$ and $(-\pi,-\pi,-\pi)_{\mathrm{EP}}^{P}+(-\pi,-\pi,-\pi)_{%
\mathrm{O}}^{P}$, respectively. Averaging the corresponding gap-resolved
contributions from $H(z)$ and $H^{P}(z)$ yields $(\bar{\Theta}_{12},\bar{%
\Theta}_{23},\bar{\Theta}_{34})=(-\pi,-2\pi,-\pi)$, giving $\mathcal{W}_{%
\mathrm{I}}=(-1/2,-1,-1/2)$. Applying the same procedure to phases II and
III yields $\mathcal{W}_{\mathrm{II}}=(1/2,-1,1/2)$ and $\mathcal{W}_{%
\mathrm{III}}=(1/2,0,1/2)$, respectively (see Supplemental Material B~\cite%
{SI} for details).

\textit{Bulk-boundary correspondence}---In phase I, $\mathcal{W}_{\mathrm{I}}=(-1/2,-1,-1/2)$, the top and bottom band gaps each support a single right-localized edge state, as predicted by $\mathcal{W}_{12}=\mathcal{W}_{34}=-1/2$, whereas the central band gap hosts a pair of left-and right-localized edge states, consistent with $\mathcal{W}_{23}=-1$ [Fig.~\ref{fig2}(f)]. In phase II, $\mathcal{W}_{\mathrm{II}}=(1/2,-1,1/2)$, and the topological phase transition from phase I to phase II involves the closing and reopening of the top and bottom band gaps [Fig.~\ref{fig2}(d)]. Consequently, $\mathcal{W}_{12(34)}$ changes from $-1/2$ to $1/2$, accompanied by a switch in edge state localization from the right boundary to the left boundary [Fig.~\ref{fig2}(g)]. In phase III, $\mathcal{W}_{\mathrm{III}}=(1/2,0,1/2)$, and the topological phase transition from phase II to phase III involves only the closing and reopening of the central band gap [Fig.~\ref{fig2}(d)]. Accordingly, $\mathcal{W}_{23}$ changes from $-1$ to $0$, accompanied by the disappearance of the pair of edge states in the central band gap [Fig.~\ref{fig2}(h)].

Geometrically, Figs.~\ref{fig4}(a)--\ref{fig4}(e) illustrate the evolution
of the EP distribution in the complex $z$ plane across these two topological
phase transitions. For the transition from phase I to phase II [Figs.~\ref%
{fig4}(a)--\ref{fig4}(c)], the unit circle initially encloses $\mathrm{EP}%
_{12(34)}$ carrying a topological charge of $-1/2$. At the transition [Fig.~%
\ref{fig4}(b)], this EP coalesces with its oppositely charged counterpart
outside the unit circle, forming $\mathrm{DP}_{12(34)}$ at $z=-1$ and
closing the top and bottom band gaps. As $J_{1}$ increases further, the two
EPs separate and exchange positions across the unit circle, leaving an
enclosed $\mathrm{EP}_{12(34)}$ with a topological charge of $+1/2$ [Fig.~%
\ref{fig4}(c)]. This exchange accounts for the change in $\mathcal{W}%
_{12(34)}$ from $-1/2$ to $1/2$, while $\mathcal{W}_{23}$ remains unchanged.
Similarly, during the transition from phase II to phase III [Figs.~\ref{fig4}%
(c)--\ref{fig4}(e)], the enclosed $\mathrm{EP}_{23}$ carrying a topological
charge of $-1/2$ coalesces with its oppositely charged counterpart, forming $%
\mathrm{DP}_{23}$ at $z=1$ and closing the central band gap [Fig.~\ref{fig4}%
(d)]. The subsequent separation and exchange of these EPs leave an enclosed $%
\mathrm{EP}_{23}$ with a topological charge of $+1/2$ [Fig.~\ref{fig4}(e)],
accounting for the change in $\mathcal{W}_{23}$ from $-1$ to $0$, while $%
\mathcal{W}_{12(34)}$ remains unchanged.

The topological characterization of the remaining four phases are obtained
from the corresponding topological phase transitions (see Supplemental
Material C~\cite{SI}), yielding $\mathcal{W}_{\mathrm{IV}}=(-1/2,0,-1/2)$, $%
\mathcal{W}_{\mathrm{V}}=(3/2,-1,3/2)$, $\mathcal{W}_{\mathrm{VI}%
}=(3/2,-2,3/2)$, and $\mathcal{W}_{\mathrm{VII}}=(1/2,-2,1/2)$. These
results predict the edge state distributions shown in Fig.~\ref{fig2}(e).

\begin{figure}[b]
\includegraphics[bb=0 0 265 128, width=8.7 cm, clip]{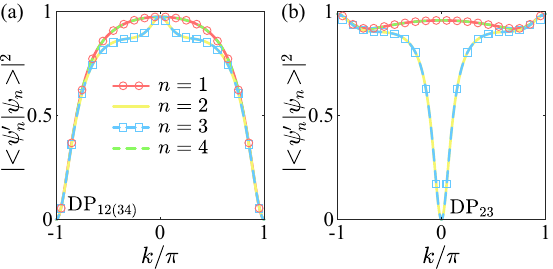}
\centering
\caption{Time refraction after a temperal interface separating (a) phases I
and II, and (b) phases II and III. $J_{1}=1/3$, $1$, and $2$ for phases I,
II, and III, respectively. The other parameters are $J_{0}=0$, $J_{2}=J_{4}=1$, and $J_{3}=2/3$. The markers denote the refractions obtained fromnumerical simulations of wave packet dynamics.}
\label{fig5}
\end{figure}

\textit{Detection of topological phase transitions}---The time boundary effect provides a powerful tool for probing topological phase transitions, whose signatures are imprinted on the vanishing of time refraction or reflection at temporal interfaces separating distinct topological phases~~\cite{LJinPRL24,LJin25PRL,HuH26PNAS}. We denote the eigenstates of the $n$th Bloch band before and after the temporal interface by $\left\vert\psi_{n}(k)\right\rangle$ and $\left\vert\psi_{n}^{\prime}(k)\right\rangle$, respectively. The intensity of eigenstate projection $\left\vert\langle\psi_{n}^{\prime}(k)|\psi_{n}(k)\rangle\right\vert^{2}$ yields a refraction/reflection after the temporal interface for the $n$th band excictation when the signs of the group velocities $dE_{n}(k)/dk$ and $dE_{n}^{\prime}(k)/dk$ are identical/opposite, and its vanishing signals the band gap closing involving the band $n$.

Figure~\ref{fig5}(a) shows the time refraction after a temporal interface separating phases I and II. The red solid, yellow solid, blue dashed, and green dashed lines correspond to $n=1$, $2$, $3$, and $4$, respectively. All four refractions vanish simultaneously at $k=\pi$, signaling the closing of the bottom and top band gaps, i.e., the topological phase transition between phases I and II. Figure~\ref{fig5}(b) shows the time refraction after a temporal interface separating phases II and III. At $k=0$, only the refractions for $n=2$ and $3$ vanish, whereas those for $n=1$ and $4$ remain finite. This signals the closing of the central band gap involving bands $2$ and $3$, i.e., the topological phase transition between phases II and III.

\begin{figure}[b]
\includegraphics[bb=0 0 426 295, width=8.7 cm, clip]{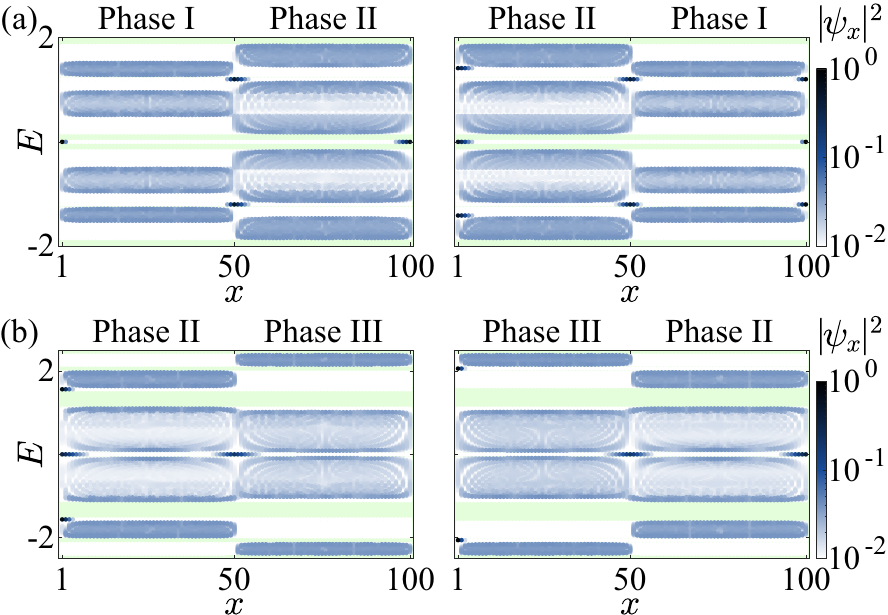}
\centering
\caption{Energy spectra and eigenstates for two inequivalent interface
configurations. (a) Phase I: $J_{1}=1/3$, phase II: $J_{1}=1$. (b) Phase II: 
$J_{1}=6/5$, phase III: $J_{1}=9/5$. The other parameters are $J_{0}=0$, $J_{2}=J_{4}=1$, and $J_{3}=2/3$.}
\label{fig6}
\end{figure}

\textit{Configuration dependent topological interface}---We construct interfaces between distinct half-integer topological phases. The resulting domain-wall states and edge-state distributions depends on the interface configuration. Permuted interface configurations are inequivalent in the absence of $\mathcal{P}$ and $\mathcal{PT}$ symmetries. Although these configurations support the same number of domain-wall states, determined by the difference in topological charges across the interface, they exhibit distinct edge-state distributions in multiple band gaps, as the edge states inherit the boundary properties of the constituent phases.

Figure~\ref{fig6}(a) displays the two interface configurations formed by phases I and II. The change in $\mathcal{W}_{12(34)}$ across the interface, corresponding to the domain-wall charge~\cite{CTChanNature21} $\left\vert\Delta\mathcal{W}_{12(34)}\right\vert=\left\vert1/2-(-1/2)\right\vert=1$, predicts one domain-wall state in each of the top and bottom band gaps for both configurations. Since $\Delta\mathcal{W}_{23}=0$, no domain-wall state occurs in the central band gap. In addition to these domain-wall states, the configuration I-II supports a pair of edge states in the central band gap, whereas the configuration II-I supports a pair of edge states localized at opposite boundaries in each of the three band gaps.

Figure~\ref{fig6}(b) displays the two interface configurations formed by phases II and III. The change in $\mathcal{W}_{23}$ across the interface, corresponding to the domain-wall charge $\left\vert\Delta\mathcal{W}_{23}\right\vert=\left\vert(-1)-0\right\vert=1$, predicts one domain-wall state in the central band gap for both configurations. Conversely, $\Delta\mathcal{W}_{12(34)}=0$, so no domain-wall states occur in the top and bottom band gaps. Beyond this domain-wall state, the configuration II-III supports one left-localized edge state in each of the three band gaps, with no right-localized edge state. By contrast, the configuration III-II supports one left-localized edge state in each of the top and bottom band gaps and one right-localized edge state in the central band gap.

\textit{Conclusion}---We have developed a unified framework for gap-resolved half-integer non-Abelian topology and demonstrated its realization in a programmable photonic lattice through site-resolved coupling control. By treating a Hamiltonian and its inversion counterpart on equal footing, we establish a quantized geometric-phase sum rule and reveal the geometric origin of half-integer topology through non-Hermitian analytic continuation. The resulting gap-resolved bulk-boundary correspondence predicts unpaired edge states and their localization switching across topological phase transitions. Furthermore, we demonstrate unique spatial-interface phenomena, where reversing the arrangement of constituent topological phases preserves the number of domain-wall states but alters the edge-state distributions, and probe topological phase transitions through temporal-interface scattering. 

Our findings open new opportunities for non-Abelian integrated photonics and acoustics~\cite{QGongAOP23,XLZhangNC25}, complementing investigations of non-Abelian gauge fields~\cite{YYangScience19,RYuNatElec22,SFanPRL23,YYangPRL24,SFanNature25,LYuanNC25} and spectral braiding~\cite{GMaNP22,SlagerNC22,HHuPRL23,BZhangPRL24,CQiuPRL25}. Promising future directions include extending programmable non-Abelian lattices to dissipative~\cite{MarandiNC23,XLZhangPRL24} and Floquet~\cite{HHuNC23,SlagerNC24} regimes. More broadly, this framework may inspire new strategies for robust wave steering in diverse metamaterial platforms, including photonic lattices~\cite{KhajavikhanNP21,RedondoNM25}, synthetic lattices~\cite{YuanReview25,YQLuPRL25}, topolectrical circuits~\cite{XZhangNC25}, and phononic crystals~\cite{ZLiuPRL24}.

\textit{Data availability}---All data supporting the findings of this
study are available from the corresponding author upon reasonable request.

\textit{Acknowledgments}---This work is supported by the National Natural
Science Foundation of China (Grants No.~12525502 and No.~12675030).

\end{document}